# Shadow Mask Fabrication of Microdevices Using Nail Polish Submicron Fibers

Yong Xie [1, 2, *], Qianjie Lei [1], Nuria Jiménez-Arévalo [2], Esteban Zamora-Amo [2], Thomas Pucher [2], Andres Castellanos-Gomez [2, *]

[1] Key Laboratory of Wide Band-Gap Semiconductor Technology & Shaanxi Key Laboratory of High-Orbits-Electron Materials and Protection Technology for Aerospace, School of Advanced Materials and Nanotechnology, Xidian University, Xi’an 710071, China.

[2] 2D Foundry research group. Instituto de Ciencia de Materiales de Madrid, Consejo Superior de Investigaciones Científicas, 28049 Madrid, Spain.

*Corresponding authors: yxie@xidian.edu.cn; andres.castellanos@csic.es

## Abstract

We present a novel, low-cost method for fabricating micro-devices using nail polish microfibers as shadow masks. A thin fiber is drawn by repeatedly touching a nail polish droplet with a wire until it partially dries and becomes viscous; lifting the wire produces a filament that is then laid onto the substrate to define narrow features for metal deposition. As-drawn fibers reach diameters down to ~2 µm and make conformal contact with diverse surfaces, enabling precise, resist-free patterning. With oxygen plasma treatment, the fibers can be thinned down to sub-micrometer diameters. Using this approach, we pattern microelectrodes on $SiO_2$/Si and polycarbonate and realize functional devices, including $MoS_2$ field-effect transistors, $MoS_2$ photodetectors, and a flexible device based on CVD-grown $MoS_2$. The method requires no photolithography, minimizes materials cost, and leverages readily available tools and consumables, providing a practical route to prototyping and education as well as laboratory microfabrication.

## Introduction

The fabrication of micro-scale devices traditionally depends on photolithography and electron-beam lithography, both of which require specialized, costly equipment and cleanroom facilities. These constraints put significant barriers, particularly for research groups focused on the synthesis of novel nanomaterials but lacking access to sophisticated microfabrication tools. Consequently, there has been growing interest in developing alternative, cost-effective methods for microdevice fabrication that democratize access to this technology.

One promising approach is the use of shadow masking techniques, which enable the deposition of materials onto substrates without the need for photolithographic processes. However, commercially available metal shadow masks typically have minimum feature sizes of around 10 µm, and many manufacturers avoid offering masks with features below 20–30 µm to maintain fabrication yield and mechanical integrity. Moreover, the inherent shadowing effect during metal evaporation (caused by the finite thickness and proximity gap of the mask) can lead to electrode bridging or shorts, which further limits the practical resolution of shadow masking. These constraints result in a significant challenge for the fabrication of devices requiring sub-10 µm electrode gaps, thereby motivating the development of custom, homebuilt approaches capable of achieving finer patterning.

Among shadow masking approaches, stencil mask lithography—a particular case of shadow masking that typically involves Microelectromechanical system (MEMS) -fabricated silicon-based masks in close contact with the substrate—has been widely explored for resist-free microfabrication. For example, Bao et al. demonstrated the fabrication of high-quality graphene devices using hard silicon stencil masks, successfully avoiding contamination associated with standard lithographic processes.[1, 2] Stencil masks have also been employed in applications such as clamping and contacting suspended two-dimensional (2D) resonators, [3, 4]as well as contacting hybrid organic–inorganic perovskite nanodevices.[5]

Building on earlier work by Staley et al., who introduced the use of ultrathin quartz filaments as simple and effective shadow masks to define micron-scale graphene devices[6], Zhang et al. extended this concept by fabricating sub-micrometer features using ultrafine quartz fibers. Their all-dry method preserved the intrinsic properties of 2D semiconductors and provided a clean alternative to lithography for sensitive materials.[7]

Additional strategies for homebuilt shadow masks have also been reported. Agarwal et al. used reusable silicon masks to pattern sub-micrometer features for biosensing and carbon nanotube-based devices.[8]Tien et al. demonstrated the use of commercially available TEM grids as low-cost masks for fabricating graphene field-effect transistors, highlighting the benefit of avoiding polymer residues.[9]More recently, Pucher et al. developed two accessible methods for rapid fabrication of shadow masks using fiber laser engraving and vinyl cutting. These approaches, demonstrated through $MoS_2$-based microdevices, achieved feature resolutions down to ~15 µm using common laboratory tools.[10]

Although existing shadow-mask approaches can yield high-quality microscale patterns, most of them demand dedicated equipment, multistep fabrication, or costly materials (barriers that keep many resource-limited or non-clean-room laboratories on the sidelines). An ideal bench-top shadow mask approach for rapid prototyping of microdevices should fulfill several key practical requirements. First, it should rely on materials and fabrication methods that are low-cost and readily available, allowing researchers to implement the technique without specialized infrastructure. Second, the method should be versatile in terms of substrate compatibility, working reliably on both rigid wafers and flexible or polymer-based substrates. Third, the approach should minimize shadowing effects during metal deposition, which become pronounced at small scales and blur feature edges, limiting conventional stencil masks for transistor channel lengths below 1 µm. Finally, the technique should allow for straightforward post-deposition narrowing or refinement of the mask features, ideally down to sub-micrometer dimensions, using standard laboratory tools such as plasma cleaners or solvent rinses. Despite numerous efforts, no existing shadow mask strategy reported to date meets all these criteria simultaneously, demonstrating the need for an accessible and scalable solution that enables sub-micrometer patterning without resorting to advanced lithographic techniques.

Here, we present a simple and cost-effective method for fabricating sub-micro-length devices using nail polish microfibers as shadow masks, requiring only a drop of nail polish and a ring-shaped wire. The wire is used to trace a thin fiber of the nail-polish across the substrate, producing fibers with diameters as small as 2 µm. These fibers act as masks for metal evaporation. In addition, using oxygen plasma systems commonly available in laboratories , the microfibers can be further thinned down to sub-micrometer diameters. This method can be applied to a wide variety of substrates including paper, leather, and polydimethylsiloxane (PDMS)

The technique here presented is straightforward, inexpensive, and does not require spezialized equipment, making it particularly suitable for laboratories with limited microfabrication capabilities. Unlike conventional shadow mask techniques, this method provides a highly accessible and flexible solution, especially for rapid prototyping of devices on both rigid and flexible substrates based on novel 2D materials.

By demonstrating its application in the fabrication of $MoS_2$-based FETs and photodetectors, we highlight its potential for creating functional devices without the need for expensive or complex fabrication infrastructure.

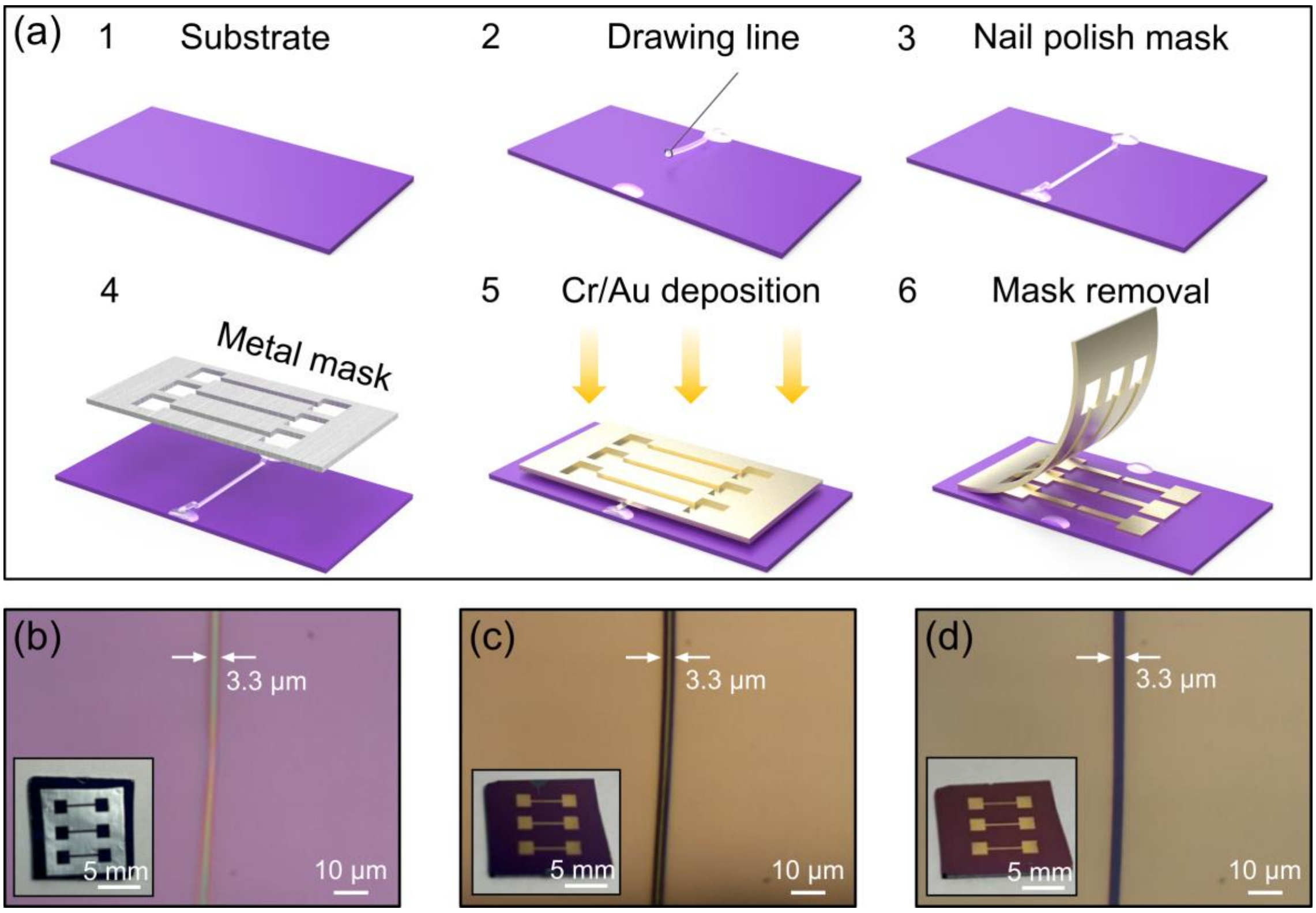

**Figure 1. Fabrication process and results using nail polish microfibers as shadow masks.** (a) Schematic of the electrodes fabrication process combined a nail polish microfiber with the aluminium shadow mask. a1-a3: The steps of drawing a nail polish line as the shadow mask using a twisted copper wire. a4: setup showing the shadow mask placed on top of the nail polish microfiber. a5: Deposition of Cr/Au onto the substrate through the shadow mask. a6: Removal of the shadow mask and the nail polish fiber, leaving patterned electrodes defined by the microfiber. (b) Optical image of the microfiber placed on the substrate prior to metal deposition (inset: overview of the mask and microfiber layout). (c) Optical image of the patterned electrodes after metal deposition and metal mask removal just before removing the nail polish microfiber (inset: overview of the substrate with electrodes). (d) Close-up view of the final device, after removing the nail-polish fiber, showing the narrow electrode gaps achieved using the nail polish microfiber (inset: overview of the completed device).

# 2 Results and Discussion

The fabrication of nail polish microfibers as shadow masks involves a straightforward and reproducible process that utilizes easily accessible materials and equipment. To begin, two droplets of liquid nail polish are deposited on opposite sides of the substrate intended for masking. These droplets act as anchoring points for the microfiber and ensure stability during its fabrication. A copper wire, twisted to form a small scoop-shaped loop, is prepared to manipulate the nail polish (as shown in Fig.1 a2). The twisted wire provides fine control over the droplet size, allowing for precise manipulation (Supplementary Fig. S1).

Using the wire loop, one of the nail polish droplets is repeatedly poked. This step continues until the nail polish begins to partially dry, a state identified by an increase in resistance to the wire’s motion (the user can easily feel that the nail polish becomes more viscous). Specifically, the optimal viscosity is confirmed when the nail polish can be drawn into a continuous filament of approximately 5 mm in length that detaches cleanly without snapping back; this step is typically completed within approximately 1 min. This partially dried state is critical for forming a stable fiber in subsequent steps. Once the optimal viscosity is achieved, the wire loop is carefully pulled away from the droplet[11] (as shown in Fig.1 a2). As the wire is lifted, a thin microfiber of nail polish is drawn out.

The formed microfiber is then stretched across the substrate by directing the wire loop towards the second droplet of nail polish. The loop is lowered until the microfiber comes into contact with the second droplet, ensuring that the fiber is secured and lies flat against the substrate surface. This step is essential for achieving a uniform and tight fiber suitable for shadow masking [11] (as shown in Fig.1 a3).

Nail polish fibers with 10 µm in diameter can be easily achieved even in the first trials. With additional practice and process optimization, fibers as small as 2 µm can be achieved (Supplementary Figs. S2 – S5). The as-drawn microfibers are inspected under an optical microscope, and only fibers within the targeted diameter range are selected as masks. The resulting fibers adhere well to the substrate surface and serve as effective shadow masks for high-precision material deposition (as shown in Fig.1 a5). Its reproducibility and adaptability make it particularly valuable for applications requiring rapid prototyping of microdevices.

The fibers that present an intimate contact with the surface resist a gently nitrogen gun blow while the fibers that are barely in contact with it get blown away, in this way we can easily determine if the shadow mask is suitable or not for evaporation.

After drawing the microfiber onto the $SiO_2$/Si substrate, we overlaid it with a laser-cut aluminum-foil shadow mask (thickness = 40 µm; method adapted from Ref.[10]), as illustrated in the inset of Figure 1b, to limit spatially the regions covered in the metallization. The mask/substrate assembly was secured with Kapton® tape and loaded into a thermal evaporator (Tecuum AG Model VCM 600 -SP3). We deposited a bilayer metal (5 nm Cr / 45 nm Au) to promote adhesion and to facilitate the subsequent deterministic transfer. Figure 1c displays the as-deposited Au electrodes with the microfiber still in place on the $SiO_2$/Si surface. Finally, a gentle lift-off in either acetone or isopropanol under mild ultrasonication cleanly dissolves the nail-polish microfiber, yielding the patterned electrodes shown in Figure 1d.

After defining the Cr/Au electrodes via shadow masking and metal evaporation, we proceeded to evaluate their functionality by fabricating $MoS_2$-based field-effect transistors. For this purpose, monolayer $MoS_2$ was mechanically exfoliated from bulk crystals (sourced from Molly Hill Mine, Quebec) onto a viscoelastic Gel-Film substrate (WF 4× 6.0 mil, GelPak). Suitable flakes were identified using transmission-mode optical microscopy,[12] and subsequently characterized by differential reflectance spectroscopy, which allowed us to determine the number of layers based on the presence and spectral position of the A- and B-exciton features (Fig. 2a-b).[13]

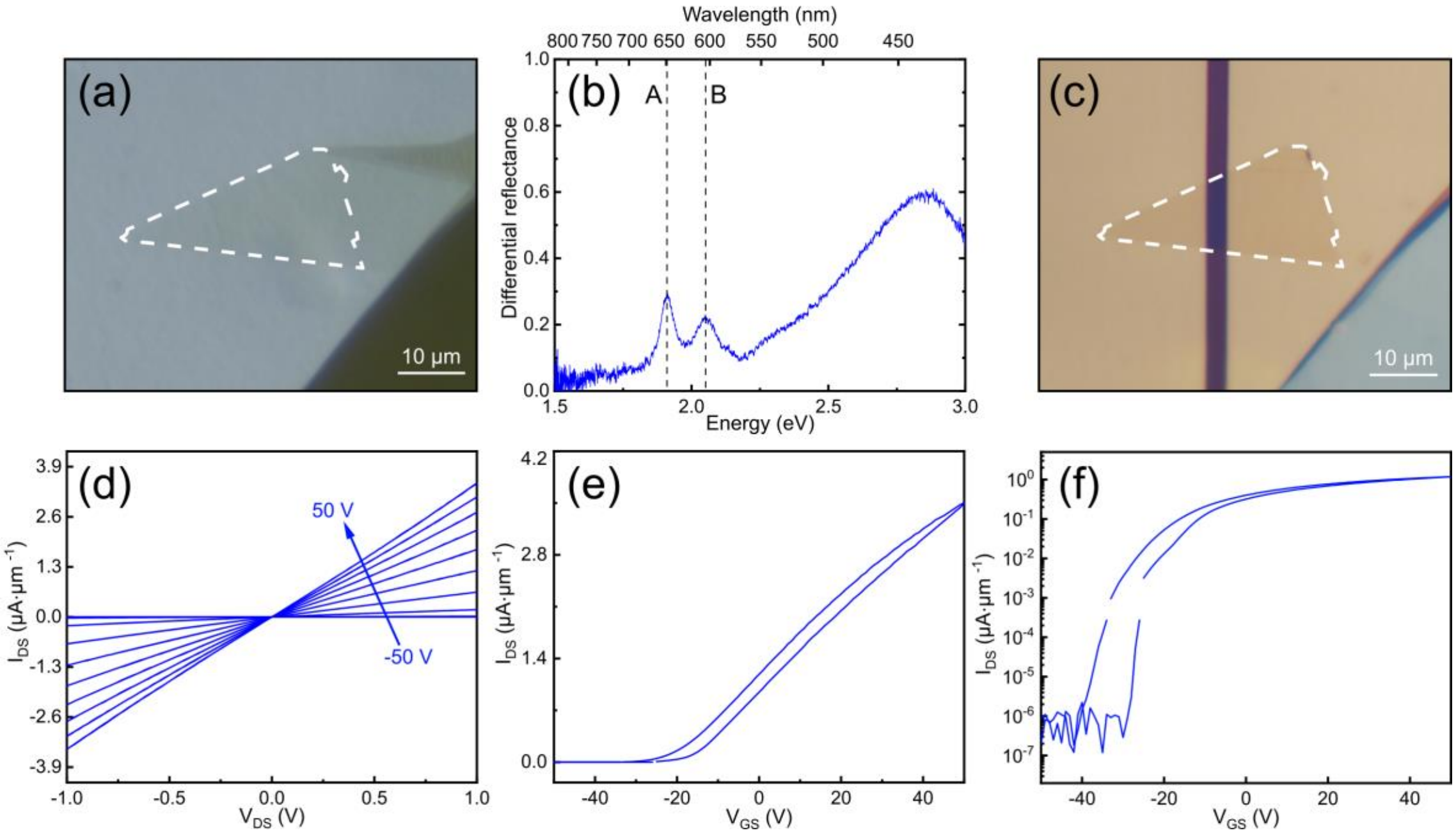

**Figure 2. Characterization of the $MoS_2$-based microdevices fabricated using nail polish microfibers as shadow masks.** (a) Optical microscopy image of an exfoliated $MoS_2$ flake on a Gel-Film substrate, highlighted by a dashed outline. (b) Differential reflectance spectrum of the $MoS_2$ flake, confirming its monolayer nature with characteristic excitonic peaks. (c) Optical microscopy image of the $MoS_2$ flake transferred to the patterned electrodes, showing alignment across the channel. (d) Output characteristics ($I_{DS}$ vs. $V_{DS}$) of the fabricated field-effect transistor under gate voltages step of 10V ($V_{GS}$ ). (e) Transfer characteristics ($I_{DS}$ vs. $V_{GS}$) in linear scale, illustrating gate-controlled modulation of current. (f) Transfer characteristics in semi-logarithmic scale, showing the subthreshold behavior and current on/off ratio of the device.

Once a monolayer was selected, it was transferred onto the pre-patterned electrodes using an all-dry deterministic transfer method.[14] To improve the contact at the metal–semiconductor interface, the assembled device was subjected to a post-transfer annealing step at 200 °C for 3 hours under high vacuum conditions.

Electrical transport measurements were performed under high-vacuum conditions using a homebuilt vacuum probe station connected to a source-measure unit (Keithley 2450). [15]The gate voltage was supplied by two unipolar benchtop power supplies (TENMA), connected in back-to-back configuration to enable sweeping $V_{GS}$ symmetrically from −50 V to +50 V despite their individual unipolar output limits. The back-gated field-effect transistor (FET) was characterized by recording the drain–source current ($I_{DS}$) as a function of both the drain–source voltage ($V_{DS}$) and the gate–source voltage ($V_{GS}$). The output characteristics (Fig. 2d) display the expected linear behavior at low bias, indicating good contact between the Cr/Au electrodes and the $MoS_2$ channel. The transfer curves (Fig. 2e, f), recorded at a fixed $V_{DS}$ = 1V, show clear n-type behavior and a current modulation over several orders of magnitude. The field-effect mobility ($\mu_{FE}$) can be extracted from the transfer curve of the back-gated transistor with the formula[16]:

$$\mu_{\mathrm{FE}} = \frac{dI_{\mathrm{DS}}}{dV_{\mathrm{GS}}} \frac{L}{W} \frac{1}{C_{\mathrm{g}} \cdot V_{\mathrm{DS}}} \qquad \text{Equation (1)}$$

Where $I_{DS}$, $V_{DS}$ and $V_{GS}$ are the source-drain current, source-drain voltage and the gate-source voltage, $C_g$ is the capacitance of the oxide, $L$ and $W$ are the length and width of the transistor. Therefore, The back-gated transistor here presented (Fig. 2c,d) exhibits an electron mobility of 17 $cm^2\ V^{-1}\ s^{-1}$,in good agreement with values reported for exfoliated single layer $MoS_2$ on $SiO_2$/Si.[16]

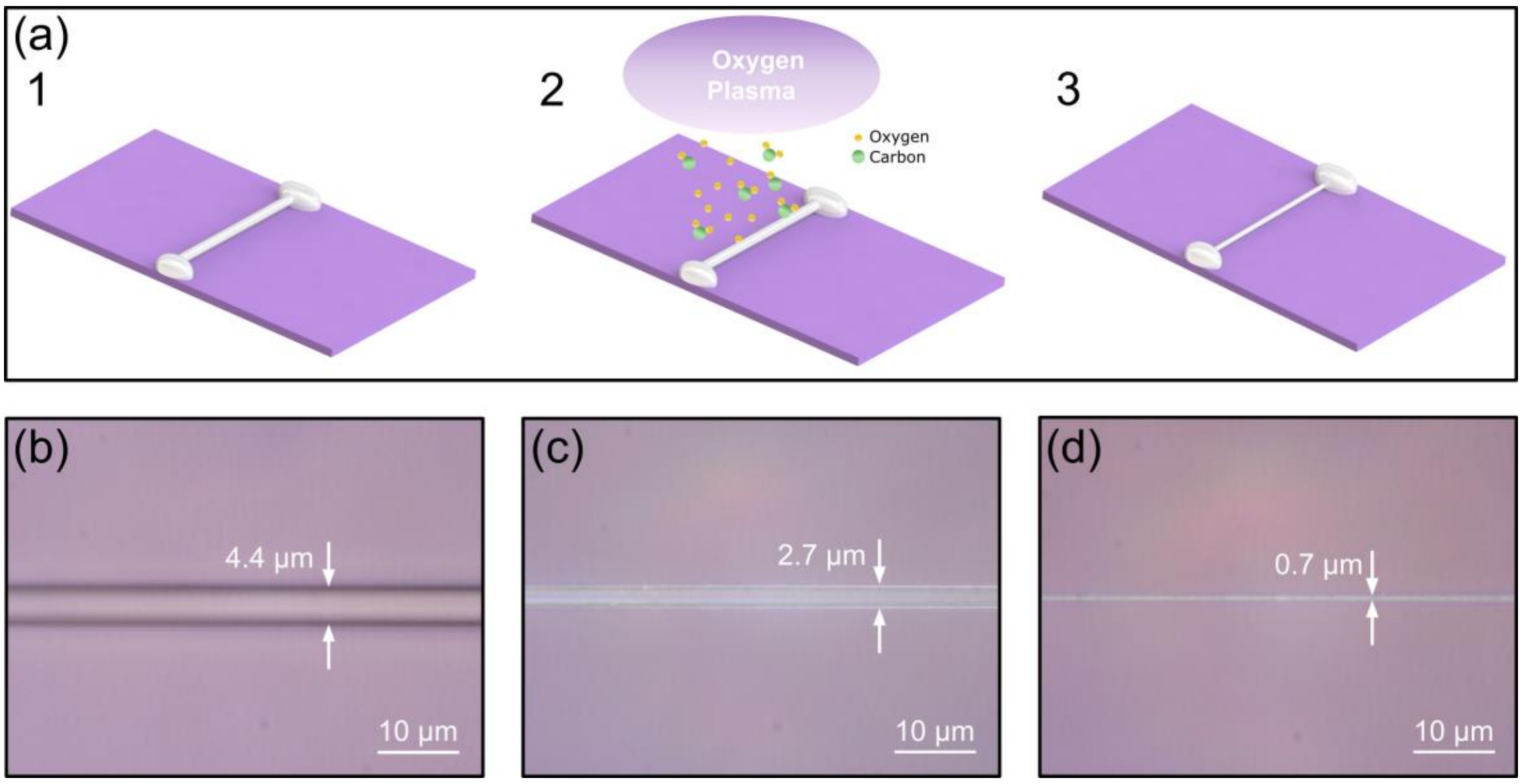

**Figure 3. Formation of a sub-micrometer fiber by oxygen-plasma thinning of a nail-polish microfiber.** (a) Schematic sequence: $a_1$ a pristine microfiber is deposited across the substrate; $a_2$ in-situ exposure to an $O_2$ plasma that progressively etches the polymer; $a_3$ final state after plasma treatment, yielding a dramatically thinner “sub-micrometer” shadow mask. (b–d) Corresponding optical micrographs of an identical microfiber on the same substrate: (b) before plasma (0 min); (c) after 60 min of $O_2$ plasma, showing a noticeable diameter reduction; (d) after 90 min, where the fiber approaches sub-micrometer width. Scale bars, 10 μm.

As nail polish consists primarily of oxidizable organic resins, its fiber diameter can be controllably reduced by oxygen plasma etching. To achieve this, we used a benchtop plasma cleaner (Diener Electronic Zepto) operating in oxygen plasma mode. The oxygen was supplied at a flow rate of 0.5 NL/h using a JY-105/JY-105W household oxygen concentrator, and the plasma system was operated at full power. Samples were placed at the center of the chamber, and different etching durations were tested to assess the reduction in fiber diameter as a function of treatment time.

Representative microfibers were subjected to oxygen plasma etching to evaluate the controllability of diameter reduction (see Supplementary Figs. S6). After approximately 120 minutes of treatment, the fiber diameters decreased from $\geqslant$ 4 μm to below 1 μm, with a corresponding etching rate of ~24 nm $min^{-1}$. Optical microscopy images acquired at selected time intervals are shown in Fig. 3b–d. Notably, the microfiber in Fig. 3d reaches sub-micrometer diameter.

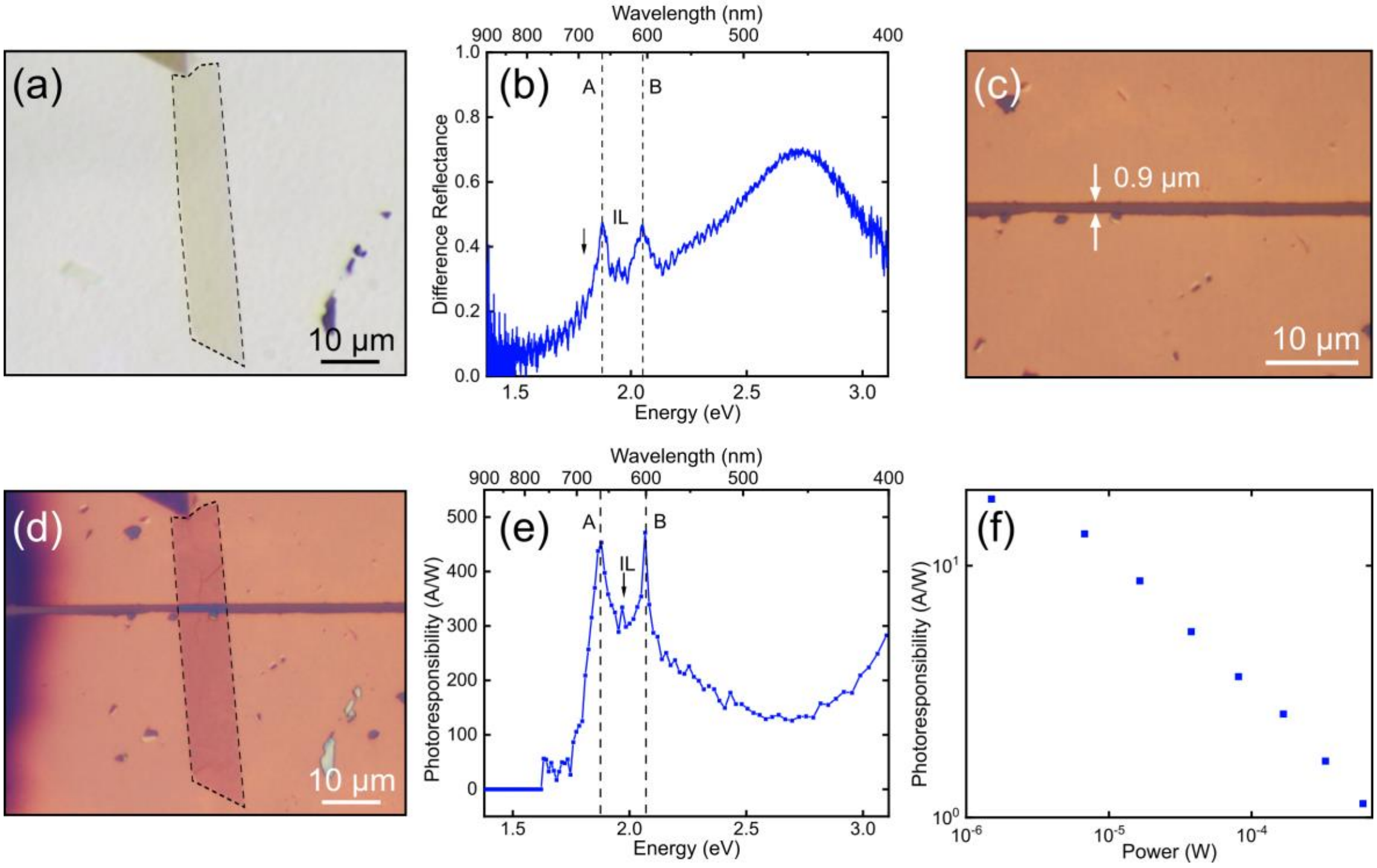

**Figure 4. Characterization of the $MoS_2$-based microdevices fabricated using nail polish microfibers as shadow masks after oxygen-plasma thinning.** (a) Optical microscopy image of an exfoliated bilayer $MoS_2$ flake on a Gel-Film substrate, highlighted by a dashed outline. (b) Differential reflectance spectrum of the $MoS_2$ flake, confirming its bilayer nature with characteristic excitonic peaks. (c) Optical microscopy image of the patterned electrodes, showing alignment across the channel. (d) Optical microscopy image of the $MoS_2$ flake transferred to the patterned electrodes, showing alignment across the channel. (e) The wavelength dependent photoresponse of the device. (f) The power dependent photoresponse of the device with 625 nm LED.

After the nail polish microfiber was etched down by the oxygen plasma, the same shadow mask procedures were used as previously (as shown in Figure 1 a: a4-a6). After metal deposition and lift-off of the microfibers, sub-micrometer metal electrode gaps are achieved (Supplementary Fig. S7). One bilayer (2L) $MoS_2$ flake on PDMS (Figure 4a) confirmed by differential reflectance spectrum (Figure 4b) was transferred onto the metal electrodes (Figure 4 c and d). The pronounced interlayer (IL) excitonic peak at ~1.9 eV verified the bilayer nature of the flake. To investigate its optoelectronic properties, the wavelength-dependent photoresponse (Figure 4e) was measured using a Bentham Xe light source coupled to a monochromator, enabling narrowband illumination of the device while recording the drain–source current as a function of excitation wavelength. The power-dependent photoresponse (Figure 4f) was characterized using a 625 nm Thorlabs LED whose driving voltage was supplied by a TENMA benchtop power source, allowing precise tuning of the optical power. The LED control and data acquisition were automated via a Matlab/Python-based platform following the methodology detailed in our recent work enabling fully programmable and reproducible measurement sequences. [17]

To demonstrate the versatility of our approach across different substrates, we fabricated devices on flexible polycarbonate (PC) films using large-area $MoS_2$ monolayers grown by chemical vapor deposition (CVD).[18, 19] The films were initially grown on $SiO_2$/Si substrates and then transferred onto Gel-Film for handling. Subsequently, the $MoS_2$ was transferred onto 250 µm-thick PC substrates with pre-patterned Cr/Au electrodes defined using nail polish microfibers shadow mask method (Fig. 5a; see Video S1 for fabrication details and Supplementary Fig. S8 for substrate-dependent etching behavior).

Optical characterization of the CVD-$MoS_2$ film on PC was performed using temperature-dependent differential reflectance spectroscopy (Fig. 5b). The observed redshift of the A and B exciton peaks with increasing temperature is consistent with previously reported behavior and serves here as a fingerprint of biaxial tensile strain induced by thermal expansion mismatch between the $MoS_2$ and the PC substrate. While this well-established shift confirms strain coupling, the key result lies in the concurrent evolution of the device’s electrical response under thermally induced strain (Fig. 5c). The temperature-dependent modulation of the transfer characteristics demonstrates that biaxial strain can be used to tune charge transport in these microdevices.[20–22] Figure 5d summarizes the strain-induced evolution of both excitonic energies and the device current, highlighting the potential of this fabrication strategy for flexible and strain-sensitive electronic applications.

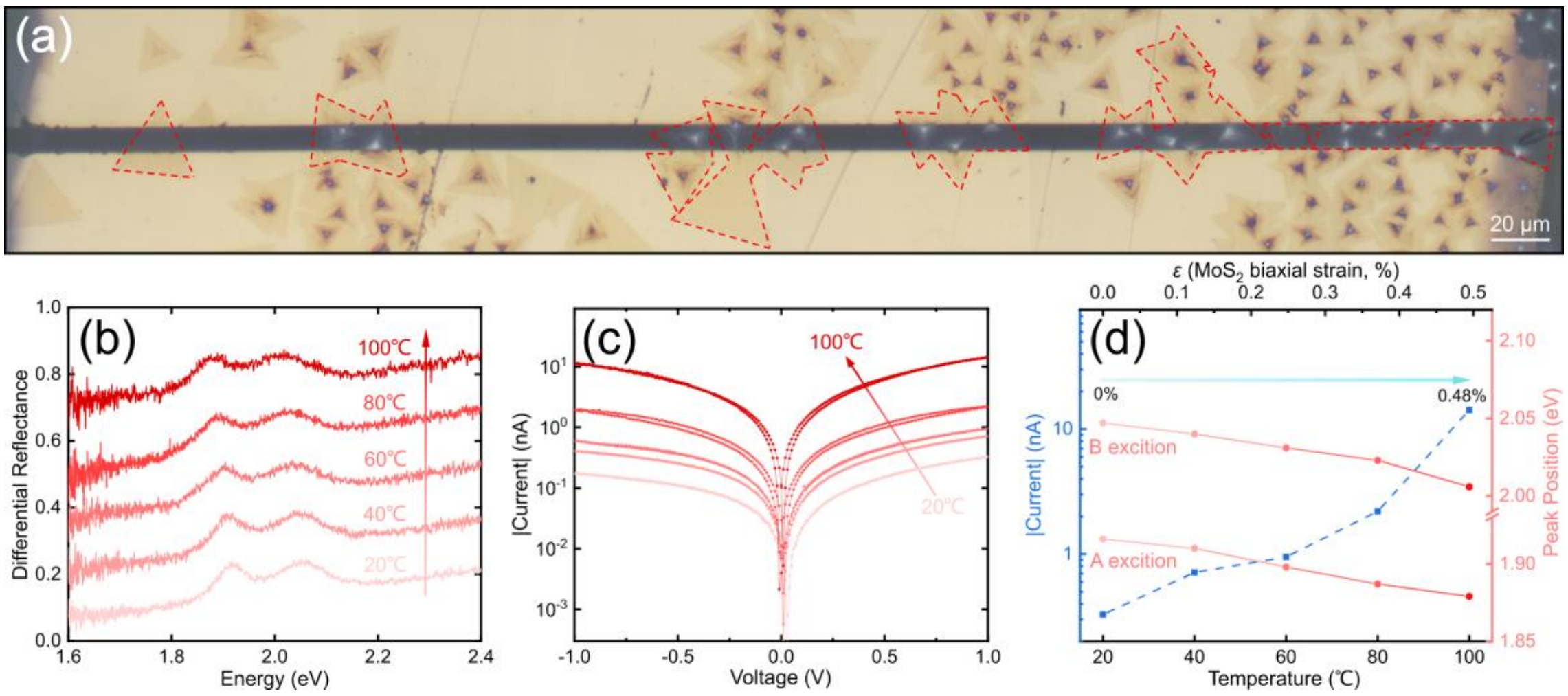

**Figure 5. Fabrication and characterization of $MoS_2$ micro-devices on a polycarbonate (PC) substrate using nail-polish microfibers as shadow masks.** (a) Optical micrograph of CVD-grown monolayer $MoS_2$ bridging pre-patterned Au electrodes on the flexible PC substrate. (b) Temperature-dependent differential-reflectance spectra of a single-layer $MoS_2$ flake on PC. The systematic red-shift of the A- and B-exciton peaks evidences biaxial tensile strain that arises from the mismatch in thermal-expansion coefficients between $MoS_2$ and the underlying PC. (c) Corresponding evolution of the device’s electrical characteristics under biaxial strain. (d) The A and B exciton peaks shift (extracted from b), and the extracted current (extracted from c) change with strain/temperature modulation.

The approach presented in this work is not limited to a specific material system or substrate. We further examined the behavior of nail-polish microwires on a variety of substrates, including leather, paper, and PDMS, as shown in Figure S8. In all cases, the nail-polish microwires exhibit good conformal contact and sufficient adhesion to the underlying surfaces. Moreover, oxygen plasma exposure consistently leads to a gradual reduction in microfiber diameter, indicating that plasma-assisted thinning of the masks is effective across different substrate types. These results further support the general applicability of the nail-polish microwire masking strategy to diverse rigid and flexible substrates.

Beyond its use as a shadow mask for metal evaporation, the nail-polish microwire can also serve as a physical mask for plasma-based material processing, offering a resist-free alternative for selected patterning steps. In particular, the microwires can locally protect underlying regions during oxygen plasma exposure, enabling spatially selective etching or chemical modification of two-dimensional materials. As demonstrated in Figure S9, this approach allows patterned oxidation of CVD-grown $MoS_2$ into $MoO_x$, where the masked regions retain the original $MoS_2$ characteristics while the exposed areas undergo controlled oxidation. This further expands the scope of the technique toward material patterning and functional modification, beyond electrode definition.

# 3 Conclusion

We introduce a simple, ultra-low-cost shadow-mask strategy in which a hand-drawn nail-polish microfiber defines the channel gap for 2D devices. Without any lithography the method delivers source- and drain-electrode separations down to $\approx 2$ µm, readily meeting the needs of back-gated $MoS_2$ transistors. Subsequent $O_2$-plasma exposure shrinks the fiber at a controlled rate of $\approx 24$ nm $min^{-1}$, enabling sub-micrometer gaps when required. Although only thermal evaporation was used here, the geometric compatibility (fiber diameter $\gg$ metal thickness) and thermal stability of dried nail polish suggest that sputtering deposition should also be feasible.

Exfoliated monolayer $MoS_2$ devices fabricated with these masks exhibit field-effect mobilities of 17 $cm^2$ $V^{-1}$ $s^{-1}$, comparable to values obtained with clean-room lithography. As the microfiber can be deposited and later removed on virtually any surface, the approach also extends to flexible electronics: large-area CVD $MoS_2$ was transferred to a 250 µm PC substrate with electrodes fabricated with the nail polish mask method and electrically probed under biaxial strain, demonstrating the technique’s utility for straintronics. Moreover, the nail-polish microfiber can also serve as an etching mask for spatially selective oxygen-plasma oxidation of $MoS_2$ (Supplementary Fig. S9), further broadening the scope of this technique.

# Supporting Information:

The Supporting Information provides detailed characterization of the nail-polish microfiber fabrication process, including wire-loop diameter control and fiber statistics under different conditions (Figures S1–S5), oxygen plasma etching rate measurements (Figure S6), AFM characterization of electrode gaps (Figure S7), substrate-dependent plasma etching behavior on flexible substrates (Figure S8), and the use of nail-polish microfibers as etching masks for $MoS_2$ oxidation (Figure S9, 10). A video demonstrating the microfiber fabrication procedure is available as Video S1.

## Acknowledgements

This work was supported by the Open Fund of State Key Laboratory of Infrared Physics (Grant No. SITP-NLIST-ZD-2024-01). A.C.-G. acknowledges funding from the Ministry of Science and Innovation (Spain) through projects TED2021-132267B-I00, PID2020-115566RB-I00, PDC2023-145920-I00, and PID2023-151946OB-I00, funded by MICIU/AEI/10.13039/501100011033. A.C.-G. also acknowledges funding from the European Research Council (ERC) through the ERC-2024-PoC StEnSo project (Grant Agreement 101185235) and the ERC-2024-SyG SKIN2DTRONICS project (Grant Agreement 101167218). N.J.A. acknowledges support from Grant JDC2023-052025-I funded by MICIU/AEI/10.13039/501100011033 and by ESF+. ICMM-CSIC authors acknowledge support from the Severo Ochoa Centres of Excellence program (Grant CEX2024-001445-S), funded by MICIU/AEI/10.13039/501100011033. The authors thank Julia Hernandez-Ruiz and Carmen Munuera (ICMM-CSIC) for their assistance with AFM measurements

## .Conflict of Interest

The authors have no conflicts to disclose.

## Author Contributions

Y.X. and A.C.-G. conceived the research idea and designed the experiments. Y.X. prepared the nail polish microfibers with the help of N.J.-A. Y.X. performed the electrical and optoelectronic measurements. Q.L. carried out the strain-dependent experiments. E.Z.-A. and T.P. performed the metal deposition processes.Y.X. and A.C.-G. analyzed the data and wrote the manuscript with input from all authors. All authors discussed the results and contributed to the final version of the manuscript.

## Data Availability Statement

The data that support the findings of this study are available from the corresponding author upon reasonable request.

## References

[1] Bao W, Liu G, Zhao Z, Zhang H, Yan D, Deshpande A, LeRoy B, Lau CN. *Nano Res* **2010**, *3*, 98–102.

[2] Zhang H, Guo X, Niu W, Xu H, Wu Q, Liao F, Chen J, Tang H, Liu H, Xu Z, Sun Z, Qiu Z, Pu Y, Bao W. *2D Mater* **2020**, *7*, 025019.

[3] Lee J, Wang Z, He K, Yang R, Shan J, Feng PX-L. *Science Advances* **2018**, *4*, eaao6653.

[4] Zheng X-Q, Xie Y, Lee J, Jia Z, Tao X, Feng P. *APL Materials* **2019**, *7*, 022523.

[5] Han B, Liu B, Wang G, Qiu Q, Wang Z, Xi Y, Cui Y, Ma S, Xu B, Hsu H. *Adv Funct Materials* **2023**, *33*, 2300570.

[6] Staley N, Wang H, Puls C, Forster J, Jackson TN, McCarthy K, Clouser B, Liu Y. *Applied Physics Letters* **2007**, *90*, 143518.

[7] Li L-A, Zhao F-Y, Zhai S-Q, Liu F-Q, Wei Z-M. *Rare Metals* **2022**, *41*, 319–324.

[8] Agarwal PB, Pawar S, Reddy SM, Mishra P, Agarwal A. *Sensors and Actuators A: Physical* **2016**, *242*, 67–72.

[9] Tien DH, Park J-Y, Kim KB, Lee N, Seo Y. *Sci Rep* **2016**, *6*, 25050.

[10] Pucher T, Bastante P, Sánchez Viso E, Castellanos-Gomez A. *Nanomanufacturing* **2023**, *3*, 347–355.

[11] Xie Y, Lei Q, Jimenez Arevalo N, Zamora Amo E, Pucher T, Castellanos-Gomez A. *Zenodo* **2025**, 16354773.

[12] Taghavi NS, Gant P, Huang P, Niehues I, Schmidt R, Michaelis de Vasconcellos S, Bratschitsch R, García-Hernández M, Frisenda R, Castellanos-Gomez A. *Nano Research* **2019**, *12*, 1691–1695.

[13] Frisenda R, Niu Y, Gant P, Molina-Mendoza AJ, Schmidt R, Bratschitsch R, Liu J, Fu L, Dumcenco D, Kis A, De Lara DP, Castellanos-Gomez A. *Journal of Physics D: Applied Physics* **2017**, *50*, 074002.

[14] Castellanos-Gomez A, Buscema M, Molenaar R, Singh V, Janssen L, van der Zant HSJ, Steele GA. *2D Materials* **2014**, *1*, 011002.

[15] Carrascoso F, Pucher T, Castellanos-Gomez A. *Zenodo* **2025**, 15148409.

[16] Xie Y, Çakıroğlu O, Hu W, He K, Puebla S, Pucher T, Zhao Q, Ma X, Munuera C, Castellanos-Gomez A. *Nano Research* **2023**, *16*, 5042–5046.

[17] Xie Y, He K, Castellanos-Gomez A. *Small Structures* **2025**, *6*, 2500173.

[18] Xie Y, Wang Z, Zhan Y, Zhang P, Wu R, Jiang T, Wu S, Wang H, Zhao Y, Nan T, Ma X. *Nanotechnology* **2017**, *28*, 084001.

[19] Yang H, Hu R, Wu H, He X, Zhou Y, Xue Y, He K, Hu W, Chen H, Gong M, Zhang X, Tan P-H, Hernández ER, Xie Y. *Nano Lett* **2024**, *24*, 2789–2797.

[20] Frisenda R, Drüppel M, Schmidt R, Michaelis de Vasconcellos S, Perez de Lara D, Bratschitsch R, Rohlfing M, Castellanos-Gomez A. *npj 2D Materials and Applications* **2017**, *1*, 10.

[21] Zhao Q, Wang T, Frisenda R, Castellanos-Gomez A. *Advanced Science* **2020**, *7*, 2001645.

[22] Gant P, Huang P, Pérez de Lara D, Guo D, Frisenda R, Castellanos-Gomez A. *Materials Today* **2019**, *27*, 8–13.